\documentclass{article}
\usepackage{PRIMEarxiv}
\usepackage[utf8]{inputenc}
\usepackage[T1]{fontenc}
\usepackage{amsmath,amssymb,amsthm,mathtools,bm}
\usepackage{booktabs,microtype,graphicx}
\usepackage{xcolor}
\usepackage{hyperref}
\usepackage{cleveref}
\hypersetup{hidelinks,pdftitle={Does End-to-End Portfolio Optimization Always Need Constrained Decision-Focused Learning?},
  pdfauthor={Christian Abou Hamad, Dorian Delacour, Theodore Gourgues-Nassans, Carl Handouka, Lucien Pena, Christian Bongiorno}}

\theoremstyle{plain}
\newtheorem{proposition}{Proposition}[section]
\newtheorem{lemma}[proposition]{Lemma}
\theoremstyle{definition}
\newtheorem{assumption}{Assumption}
\theoremstyle{remark}

\DeclareMathOperator*{\argmin}{arg\,min}

\date{}
\title{Does End-to-End Portfolio Optimization Always Need Constrained Decision-Focused Learning?}
\author{%
\textbf{Christian Abou Hamad\textsuperscript{1} \quad Dorian Delacour\textsuperscript{1} \quad Theodore Gourgues-Nassans\textsuperscript{1}} \\[2pt]
\textbf{Carl Handouka\textsuperscript{1} \quad Lucien Pena\textsuperscript{1} \quad Christian Bongiorno\textsuperscript{2,\hyperlink{corresponding-email}{*}}} \\[6pt]
{\normalfont\small\shortstack[c]{\textsuperscript{1}Université Paris-Saclay, CentraleSupélec, \\
91190, Gif-sur-Yvette, France}} \\[3pt]
{\normalfont\small\shortstack[c]{\textsuperscript{2}Université Paris-Saclay, CentraleSupélec, \\
Mathématiques et Informatique pour la Complexité et les Systèmes, \\
91190, Gif-sur-Yvette, France}} \\[4pt]
{\normalfont\small \hypertarget{corresponding-email}{\textsuperscript{*}}\,\href{mailto:christian.bongiorno@centralesupelec.fr}{\texttt{christian.bongiorno@centralesupelec.fr}}}%
}

\begin{document}
\maketitle
\thispagestyle{empty}

\begin{abstract}
End-to-end portfolio learning trains a covariance model directly on the realized risk of the portfolio it produces. When an investor cannot sell short, it feels natural to place a long-only optimizer inside the training loop to match the mandate. We test whether this alignment helps or whether forbidding short sales blocks the learning signal. Because a long-only minimum-variance portfolio holds few stocks in a large market, small changes to the risk or correlations of excluded stocks do not move the weights, leaving most covariance entries with zero direct gradient. We compare identical networks on US equities (2000--2025) trained unconstrained, long-only, or with limited short exposure. On long-only portfolios, unconstrained training performs at least as well; on long-short portfolios, long-only training increases realized variance by about 31\%. Brief fine-tuning allowing limited short exposure removes roughly half this excess variance, with little change in long-only risk. Long-only training also assigns more risk to the spread between high- and low-beta stocks, yet both networks almost always choose the same constrained hedge. In our tests, a single covariance network trained with the closed-form unconstrained solution serves both mandates.
\end{abstract}


\section{Introduction}

Building a minimum-variance portfolio requires a single input, a forecast of the future covariance matrix of asset returns, which an optimizer converts into fully invested weights with the lowest predicted risk~\cite{markowitz1952}. In a large stock market, estimating that matrix is notoriously hard. A universe of $n = 1{,}000$ stocks has nearly half a million correlations, whereas a few years of daily returns provide only about a thousand observations per stock, and stretching the history further mixes different market regimes~\cite{munnix2012states}. Under this noise, sample eigenvalues spread out too widely~\cite{marchenko1967distribution,laloux1999noise}. Because an unconstrained minimum-variance optimizer inverts the covariance matrix, it loads heavily on low-variance directions where risk is most underestimated, and short positions magnify this problem by cancelling broad market risk to chase noisy combinations of stocks~\cite{pafka2003noise}.

Two classical approaches tackle this fragility from opposite ends. Covariance cleaning improves the estimate before optimization, using linear shrinkage toward a simple target~\cite{ledoit2003improved,ledoit2004well}, nonlinear eigenvalue shrinkage~\cite{ledoit2012nonlinear,ledoit2017nonlinear}, or random matrix theory~\cite{plerou2002random,bun2017cleaning}. Portfolio constraints regularize the weights directly~\cite{frost1988informative}. Jagannathan and Ma~\cite{jagannathan2003risk} showed that forbidding short sales in a minimum-variance portfolio acts like shrinking extreme entries of the sample covariance matrix, and DeMiguel et al.~\cite{demiguel2009generalized} linked weight-norm limits, including caps on gross exposure, to structured covariance shrinkage.

End-to-end (or decision-focused) learning combines estimation and optimization by training a forecasting model directly on the realized performance of the decisions it produces, either through differentiable convex optimization layers~\cite{donti2017task,amos2017optnet,agrawal2019differentiable} or through convex surrogate losses for linear objectives~\cite{elmachtoub2022smart}; see~\cite{mandi2024,sadana2025} for recent surveys. In portfolio construction, this paradigm has been applied to return forecasting, risk budgeting, and robust or cardinality-constrained allocation~\cite{bengio1997financial,butler2023integrating,costa2023,uysal2024end,chenreddy2024,anis2025}. For large covariance matrices, RIEnet~\cite{bongiorno2025} uses neural networks to clean the eigenvalues of the sample correlation matrix and individual stock volatilities, training them to minimize the realized variance of a minimum-variance portfolio. In RIEnet, training always uses the closed-form unconstrained portfolio, even when the resulting covariance matrix is later passed to a long-only solver. From a decision-focused viewpoint, this looks mismatched: if the investor cannot sell short, training through a differentiable long-only optimizer should align the training gradient with the actual mandate and focus the network on errors that matter for long-only weights.

There is, however, an opposing effect. A long-only minimum-variance portfolio leaves out most stocks in a large market~\cite{clarke2011minimum}. Whenever a stock is clearly excluded from the portfolio, small changes to its predicted variance or correlations do not move the optimal weights, so its covariance entries receive zero training gradient. Training through a long-only layer therefore gives the network only a partial view of the covariance matrix. This raises a simple question: does training through a long-only layer produce a better covariance forecast, or does the missing gradient signal damage the learned matrix without improving long-only risk? The answer also matters in practice. Asset managers often run minimum-variance strategies under several short-sale rules~\cite{almazan2004constrain}, and risk limits can tighten suddenly after market stress~\cite{beber2013bans}, long before a new network can be trained and validated. If one unconstrained model works cleanly across mandates, a single fit can serve all of them at much lower computational cost.

We test this question with a crossed experiment on the 1{,}000 largest eligible US stocks from 2000 to 2025. Because the portfolio optimization layers have no trainable parameters, a covariance network trained under one set of portfolio constraints can be evaluated under another without retraining. For each test year, we train two RIEnet models using the same expanding training sample, training batches, and initial network parameters. Their portfolio optimization layers use the closed-form budget-only solution ($\text{LS}$) and an exact differentiable long-only solver ($\text{LO}$), respectively. We then fine-tune the long-only model under a gross-exposure constraint allowing a maximum short exposure of 5\%. Evaluating each model with and without short-sale constraints shows how its covariance forecast performs under each rule.

Our results reveal a pronounced asymmetry. When tested on long-only portfolios, unconstrained training yields 2.8\% lower realized variance than long-only training, although the confidence interval just includes zero. Under long-short evaluation, however, the reverse transfer leads to a substantial deterioration in performance. The long-only-trained network yields approximately 31\% higher realized variance over the full sample and underperforms the unconstrained-trained network in 24 of the 26 test years. Fine-tuning with up to 5\% short exposure removes half of that extra long-short variance with little change in long-only risk, consistent with zero-weight exclusion playing a central role. To see how the two networks assess risk, we compare their forecasts for five long-short stock spreads. Long-only training assigns a larger share of risk to the spread between high- and low-beta stocks. The two forecasts nevertheless lead to the same hedge whenever both would call for a short position beyond the permitted limit.

\subsection{Related work}

Existing work on end-to-end portfolio learning is split on whether portfolio constraints belong inside the training loop. For minimum-variance covariance estimation, Butler and Kwon~\cite{butler2021,butler2023coap} differentiate through long-only quadratic programs during training, whereas RIEnet~\cite{bongiorno2025} and Kim, Tae, and Lee~\cite{kim2025} use the closed-form unconstrained portfolio. Bongiorno et al.~\cite{bongiorno2025} noted vanishing-gradient issues with constrained layers, yet left a direct test open. A similar tension runs through the wider decision-focused learning literature. Training directly on the downstream objective can help when the forecasting model is misspecified, while standard separate estimation often retains lower variance or faster convergence when misspecification is mild~\cite{hu2022,elmachtoub2025,lan2025}. Pure decision-focused losses can also overfit or fall behind simpler training proxies~\cite{loke2026,schutte2026}, and models tuned to a single constraint set often lose ground when constraints change at test time~\cite{berden2024,tang2023}.

The zero-gradient mechanism behind our results connects to a well-studied difficulty in constrained end-to-end learning. In linear and combinatorial problems, solutions sit at corners of the feasible set and produce zero gradients almost everywhere, which led to quadratic smoothing, interior barriers, and surrogate losses~\cite{wilder2019,mandi2020intopt,elmachtoub2022smart}. Projections onto the simplex share the same property on excluded assets~\cite{martins2016}, and recent analyses of convex layers show that active inequality constraints strip out gradient components normal to the active set~\cite{veviurko2024,lee2026pear}. Some portfolio layers avoid this boundary by construction; for instance, risk budgeting uses a logarithmic barrier that keeps every weight strictly positive~\cite{uysal2024end}. Long-only minimum-variance portfolios have no such barrier, and faster backward solvers based on ADMM or active-set factorizations~\cite{butler2023coap,pan2024bpqp} speed up differentiation without restoring gradients on excluded pairs.

Two broad strategies address this loss of signal. One keeps the constrained layer in the loop and adds smoothing or injected normal gradients~\cite{veviurko2024,lee2026pear}. The other drops hard constraints during training while keeping them at evaluation, an idea explored in combinatorial optimization and Lagrangian decompositions~\cite{mandi2020rel,sahoo2023,eilleschanway2026}. Classical portfolio theory already shows that short-sale limits regularize noisy covariances when building the final portfolio~\cite{jagannathan2003risk,demiguel2009generalized}. Our crossed experiment tests the complementary question of whether putting those same limits inside the training loop improves a large covariance model or hurts its accuracy across mandates.

\section{Covariance learning under portfolio constraints}
\label{sec:cvxpy}

All three training regimes use the same forecasting network and the same objective, the realized portfolio variance. The portfolio rule determines which optimization layer turns a predicted covariance matrix into portfolio weights. To see why this choice changes what the network learns, we trace how the optimal weights and their gradients behave with and without short-sale limits, and we show how to compare two learned matrices without being misled by shifts that no fully invested portfolio can detect.

Let $\mathbf{R} \in \mathbb{R}^{\Delta t_{\mathrm{in}} \times n}$ be a trailing window of $\Delta t_{\mathrm{in}}$ daily returns for $n$ stocks. A covariance network $f_\theta$ maps $\mathbf{R}$  to a symmetric positive-definite forecast $\hat{\boldsymbol{\Sigma}}_\theta = f_\theta(\mathbf{R}) \in \mathbb{S}_{++}^n$.

Let $\mathcal{P}$ denote a portfolio optimization problem, characterized by an objective function and a feasible set, and let $\mathbf{w}_{\mathcal{P}}^*(\hat{\boldsymbol{\Sigma}})$ denote its solution for a given covariance estimate. Throughout this work, we consider fully invested portfolios, 
satisfying $\mathbf{1}^T\mathbf{w}=1$. Holding the resulting weights fixed over the next
$\Delta t_{\mathrm{out}}$ trading sessions gives the realized variance loss
\begin{equation}
\ell(\mathcal{P}\mid\hat{\boldsymbol{\Sigma}}) :=
\mathbf{w}_{\mathcal{P}}^*(\hat{\boldsymbol{\Sigma}})^T
\boldsymbol{\Sigma}^{\mathrm{out}}
\mathbf{w}_{\mathcal{P}}^*(\hat{\boldsymbol{\Sigma}}),
\label{eq:loss}
\end{equation}
where $\boldsymbol{\Sigma}^{\mathrm{out}} \in \mathbb{S}_+^n$ is the realized sample covariance matrix over the holding period. 

End-to-end training minimizes $\ell(\mathcal{P}\mid f_\theta(\mathbf{R}))$ over the network parameters $\theta$ across training examples. The portfolio optimization problem used during training need not coincide with that used at evaluation. In our experiments, we consider minimum-variance optimization and vary only the constraints imposed on the portfolio weights.

For $f_\theta$, we use the RIEnet architecture~\cite{bongiorno2025} identically across all training instances. A learned lag kernel reweights past days and softly clips extreme returns before forming the sample correlation matrix. Keeping the sample eigenvectors $\mathbf{V}$, a bidirectional recurrent layer~\cite{schuster1997bidirectional} cleans the sample eigenvalues as a sequence, while a feed-forward branch cleans individual stock volatilities. Putting the cleaned correlation matrix (normalized to unit diagonal) back together with the cleaned volatilities gives $\hat{\boldsymbol{\Sigma}}_\theta$ (Appendix~\ref{ssec:implementation}).

\subsection{Constraint-induced sparsity in covariance gradients}
\label{ssec:gradients}

When short sales are unrestricted, the minimum-variance portfolio has the closed-form solution~\cite{merton1972frontier}
\begin{equation}
\mathbf{w}_{\text{LS}}^*(\hat{\boldsymbol{\Sigma}}) = \argmin_{\mathbf{w} \in \mathcal{W}_{\mathrm{LS}}} \mathbf{w}^T \hat{\boldsymbol{\Sigma}} \mathbf{w}
= \frac{\hat{\boldsymbol{\Sigma}}^{-1} \mathbf{1}}{\mathbf{1}^T \hat{\boldsymbol{\Sigma}}^{-1} \mathbf{1}},
\qquad \mathcal{W}_{\mathrm{LS}} := \{\mathbf{w} \in \mathbb{R}^n \mid \mathbf{1}^T \mathbf{w} = 1\}.
\label{eq:closedform}
\end{equation}
We refer to this as the budget-only solution and denote networks trained using this formulation by $\text{LS}$. Because $\hat{\boldsymbol{\Sigma}}^{-1}$ couples every stock to every other stock, every entry of the covariance matrix affects the optimal weights and can receive a training gradient.

A long-only mandate requires all weights to be non-negative and sum to one, and solves the quadratic program
\begin{equation}
\mathbf{w}_{\text{LO}}^*(\hat{\boldsymbol{\Sigma}}) = \argmin_{\mathbf{w} \in \mathcal{W}_{\mathrm{LO}}} \mathbf{w}^T \hat{\boldsymbol{\Sigma}} \mathbf{w},
\qquad \mathcal{W}_{\mathrm{LO}} := \{\mathbf{w} \in \mathcal{W}_{\mathrm{LS}} \mid \mathbf{w} \ge \mathbf{0}\}.
\label{eq:layer}
\end{equation}
We label networks trained through this layer $\text{LO}$. To connect the two extremes approches, we also consider a cap on gross exposure~\cite{demiguel2009generalized,fan2012gross},
\begin{equation}
\mathbf{w}_g^*(\hat{\boldsymbol{\Sigma}}) = \argmin_{\mathbf{w} \in \mathcal{W}_g} \mathbf{w}^T \hat{\boldsymbol{\Sigma}} \mathbf{w},
\qquad \mathcal{W}_g := \{\mathbf{w} \in \mathcal{W}_{\mathrm{LS}} \mid \|\mathbf{w}\|_1 \le g\},\quad g \ge 1.
\label{eq:gross_leverage}
\end{equation}
A fully invested portfolio with gross exposure $\|\mathbf{w}\|_1$ puts $(\|\mathbf{w}\|_1 + 1)/2$ of capital in long positions and $(\|\mathbf{w}\|_1 - 1)/2$ in short positions. Thus $g = 1$ forces all weights to be non-negative and recovers the $\text{LO}$ optimization, any $g > 1$ caps total short exposure at $(g - 1)/2$, and the $\text{LS}$ optimization is recovered once $g \ge \|\mathbf{w}_{\text{LS}}^*(\hat{\boldsymbol{\Sigma}})\|_1$.

\begin{figure}[!htb]
\centering
\includegraphics[width=\linewidth]{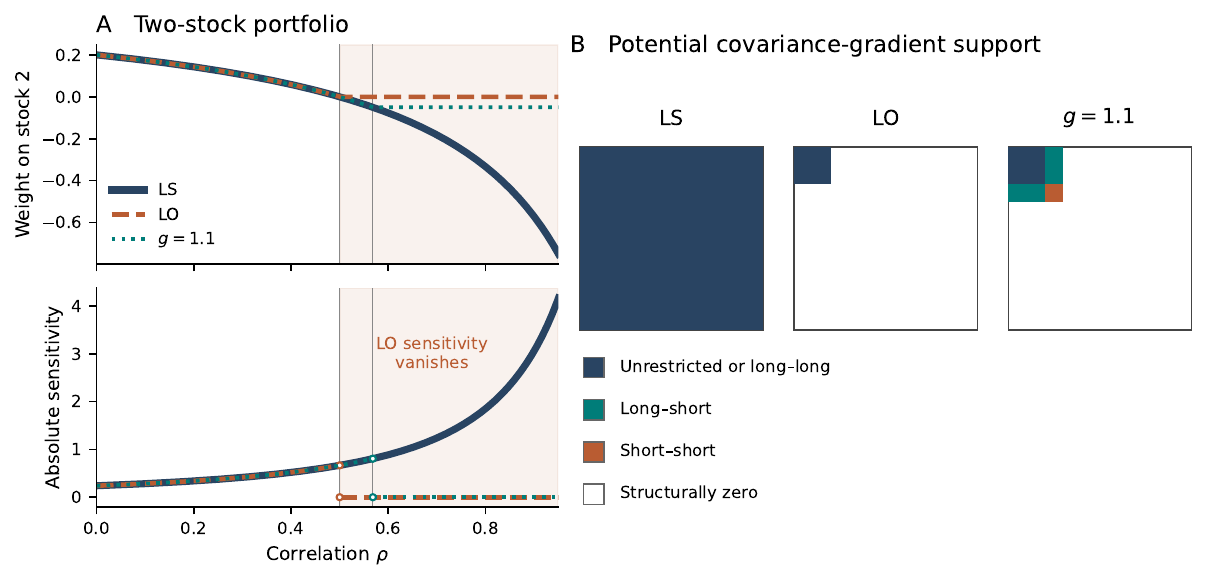}
\caption{Effect of portfolio constraints on covariance gradients. Panel A (left) considers the two-stock example of  Eq.~\eqref{eq:two_stock} with $\sigma_1 = 1$ and  $\sigma_2 = 2$, for which $w_{2,\text{LS}}^*(\rho) = (1-2\rho)/(5-4\rho)$ and $|\partial w_{2,\text{LS}}^*/\partial\rho| = 6/(5-4\rho)^2$.  The upper plot shows the optimal weight of the riskier stock, while the lower plot shows its absolute sensitivity to the  estimated correlation. Under long-only optimization, the weight  $\max\{0, w_{2,\text{LS}}^*(\rho)\}$ and its sensitivity are zero for $\rho > 0.5$ (shaded region). Under the gross-exposure constraint $g = 1.1$, the weight and its sensitivity coincide with those of the budget-only solution for $\rho < 25/44 \approx 0.568$. Above this threshold, the weight is fixed at $-0.05$ and its sensitivity is zero. Panel B (right) considers the general $n$-dimensional minimum-variance problem and illustrates the possible support of the covariance gradient
$\nabla_{\hat{\boldsymbol{\Sigma}}}\ell$. Stocks are grouped according to their optimal weights into
long positions $\mathcal{A}^+$, short positions $\mathcal{A}^-$, and excluded stocks $\mathcal{A}^c$. The budget-only formulation imposes no structural zeros on the gradient. Under long-only constraints and strict complementarity, the gradient in Eq.~\eqref{eq:grad_shat_main} is confined to the block $\mathcal{A}^+ \times \mathcal{A}^+$. In the training examples examined in Appendix~\ref{ssec:implementation}, this block contains a median of 17.3\% of eligible stocks and 2.9\% of eligible off-diagonal stock pairs. Under a binding gross-exposure constraint and locally fixed portfolio support, the gradient can be non-zero
over $(\mathcal{A}^+ \cup \mathcal{A}^-) \times (\mathcal{A}^+ \cup \mathcal{A}^-)$, including the cross-covariances between long and short positions. Block sizes are illustrative.}
\label{fig:mechanism}
\end{figure}

A two-stock example illustrates how portfolio constraints affect the optimal weights and their sensitivity to the estimated covariance matrix. (Figure~\ref{fig:mechanism}, left panel). Let stock 1 have volatility $\sigma_1$, stock 2 have higher volatility $\sigma_2 > \sigma_1$, and let $\rho$ be their correlation. Under the budget-only rule (Eq.\eqref{eq:closedform}), the optimal weight on the riskier stock is
\begin{equation}
w_{2,\text{LS}}^*(\rho) = \frac{\sigma_1^2 - \rho \sigma_1 \sigma_2}{\sigma_1^2 + \sigma_2^2 - 2\rho \sigma_1 \sigma_2},
\label{eq:two_stock}
\end{equation}
which becomes negative whenever $\rho > \sigma_1 / \sigma_2$. For example, if $\sigma_2 = 2\sigma_1$, the portfolio shorts stock 2 as soon as $\rho > 0.5$, using the riskier stock to hedge common risk out of stock 1. Across the full range of $\rho$, the slope $\partial w_{2,\text{LS}}^* / \partial \rho$ never vanishes and even steepens as $\rho \to 1$, so errors in $\sigma_1$, $\sigma_2$, or $\rho$ move the weights and produce a training gradient. Under the long-only optimization, however, $w_{2,\text{LO}}^*(\rho) = \max\{0, w_{2,\text{LS}}^*(\rho)\}$ remains zero for all $\rho > \sigma_1 / \sigma_2$. Across that entire region, small errors in $\sigma_2$ or $\rho$ leave the portfolio 100\% in stock 1, creating a flat zone where the training gradient is identically zero. Adding a tight gross cap ($g = 1.1$, capping the short weight at $-0.05$) pushes that flat zone outward and reopens a narrow strip where correlation errors move the hedge again.

In $n$ dimensions, the long-only solution splits the market into held stocks $\mathcal{A} = \{i \mid w_i^* > 0\}$ and excluded stocks $\mathcal{A}^c$. From the Karush--Kuhn--Tucker (KKT) conditions of the long-only optimization problem (Appendix~\ref{app:kkt}), the Lagrange multiplier associated with the non-negativity constraint on asset $i$ is given by $\mu_i = 2 \bigl[ (\hat{\boldsymbol{\Sigma}} \mathbf{w}^*)_i - (\mathbf{w}^*)^T \hat{\boldsymbol{\Sigma}} \mathbf{w}^* \bigr]$. This quantity measures the marginal increase in predicted portfolio variance when reallocating a small fraction of capital from the existing portfolio to asset $i$. At the optimum, every held stock has $\mu_i = 0$ (all held stocks have the same predicted covariance with the portfolio), while every excluded stock has $\mu_i \ge 0$. Given the active set $\mathcal{A}$, the long-only weights are simply the budget-only solution restricted to the held block $\hat{\boldsymbol{\Sigma}}_{\mathcal{A}\mathcal{A}}$:
\begin{equation}
\mathbf{w}_{\mathcal{A}}^* = \frac{\hat{\boldsymbol{\Sigma}}_{\mathcal{A}\mathcal{A}}^{-1} \mathbf{1}_{\mathcal{A}}}{\mathbf{1}_{\mathcal{A}}^T \hat{\boldsymbol{\Sigma}}_{\mathcal{A}\mathcal{A}}^{-1} \mathbf{1}_{\mathcal{A}}}, \qquad \mathbf{w}_{\mathcal{A}^c}^* = \mathbf{0}.
\label{eq:restricted}
\end{equation}
Under strict complementarity ($\mu_i > 0$ for every excluded stock $i \in \mathcal{A}^c$), every excluded stock is strictly unattractive, so small changes in $\hat{\boldsymbol{\Sigma}}$ do not change which stocks are held~\cite{lewis2002active}. Since Eq.~\eqref{eq:restricted} depends only on $\hat{\boldsymbol{\Sigma}}_{\mathcal{A}\mathcal{A}}$, any small change to a covariance entry involving an excluded stock leaves both $\mathbf{w}^*$ and the realized loss unchanged to first order. An explicit expression for the covariance gradient can be obtained by implicit differentiation of the KKT conditions~\cite{amos2017optnet,agrawal2019differentiable}. Given the gradient of the loss with respect to the portfolio weights, $\mathbf{q} = 2\boldsymbol{\Sigma}^{\text{out}}\mathbf{w}^*$, we solve the adjoint linear system
\[
\mathbf{K}^T\mathbf{y} =
\begin{pmatrix}
\mathbf{q} \\
\mathbf{0} \\
0
\end{pmatrix},
\]
where $\mathbf{K}$ is the Jacobian of the KKT system defined in Appendix~\ref{app:implicit}. Let $\mathbf{y}_1 \in \mathbb{R}^n$ denote the first $n$ components of $\mathbf{y}$. The gradient with respect to the predicted covariance matrix is then
\begin{equation}
\mathbf{G} := \nabla_{\hat{\boldsymbol{\Sigma}}}\ell
= -\bigl(\mathbf{y}_1(\mathbf{w}^*)^T
+ \mathbf{w}^*\mathbf{y}_1^T\bigr),
\label{eq:grad_shat_main}
\end{equation}
as derived in Appendix~\ref{app:vjp}. Under positive definiteness and strict complementarity, the adjoint system implies that $y_{1,i}=0$ whenever $w_i^*=0$ (Appendix~\ref{app:gradient_structure}). Since both $\mathbf{w}^*$ and $\mathbf{y}_1$ are zero outside $\mathcal{A}$, every entry of $\mathbf{G}$ outside the block $\mathcal{A}\times \mathcal{A}$ is zero (Figure~\ref{fig:mechanism}, right panel).

In large stock markets, this loss of gradient is severe. Evaluating the final $\text{LO}$ networks on 4{,}160 training examples (Appendix~\ref{ssec:implementation}) shows that the median long-only portfolio holds only 17.3\% of eligible stocks. Because a stock pair sits inside $\mathcal{A} \times \mathcal{A}$ only if both stocks are held, roughly 97\% of off-diagonal pairs (all but a median 2.9\%) fall outside the held block and get zero direct gradient on a typical training step.

In a spectral covariance model, each eigenvalue contributes to multiple covariance entries through its associated eigenvector.  Updating an eigenvalue using information from the held stocks  can therefore also modify covariances involving excluded stocks.  Consider a spectral model  $\hat{\boldsymbol{\Sigma}} = \mathbf{B}\boldsymbol{\Lambda}\mathbf{B}^T$  with basis columns $\mathbf{b}_k$ held fixed  (Appendix~\ref{app:gradient_structure}). Differentiating  Eq.~\eqref{eq:loss} with respect to the $k$-th eigenvalue coefficient gives
\begin{equation}
\frac{\partial \ell}{\partial \Lambda_{kk}} = \mathbf{b}_k^T \mathbf{G} \mathbf{b}_k = \mathbf{b}_{k,\mathcal{A}}^T \mathbf{G}_{\mathcal{A}\mathcal{A}} \mathbf{b}_{k,\mathcal{A}},
\label{eq:spectral_grad}
\end{equation}
where $\mathbf{b}_{k,\mathcal{A}}$ keeps only the entries of $\mathbf{b}_k$ on the held stocks $\mathcal{A}$. Eq.~\eqref{eq:spectral_grad} explains both why $\text{LO}$ training still produces a working covariance matrix and why it can develop blind spots. Every coefficient $\Lambda_{kk}$ can still get a non-zero update through the held coordinates $\mathbf{b}_{k,\mathcal{A}}$, and the held set shifts across dates and training samples. Still, whenever a whole group of stocks is routinely left out of long-only minimum-variance portfolios (such as high-beta stocks~\cite{clarke2011minimum}), each eigenvalue is trained mostly through the loadings of its eigenvector on the stocks that are held.

When limited short selling is allowed through the gross-exposure constraint of Eq.~\eqref{eq:gross_leverage}, the support of the covariance gradient changes (Figure~\ref{fig:mechanism}, right panel). Under a binding cap $g > 1$, the portfolio includes long positions $\mathcal{A}^+ = \{i \mid w_i^* > 0\}$ and short positions $\mathcal{A}^- = \{i \mid w_i^* < 0\}$, with total long weight $(g+1)/2$ and total short weight $-(g-1)/2$. For a locally constant portfolio support, the covariance gradient can be non-zero over $(\mathcal{A}^+ \cup \mathcal{A}^-) \times (\mathcal{A}^+ \cup \mathcal{A}^-)$. Even a small short exposure can therefore provide direct gradient information on the cross-covariances between long and short positions. By comparing $\text{LO}$, limited gross exposure ($g = 1.1$), and $\text{LS}$, we investigate the extent to which gradient sparsity affects covariance learning.

\subsection{Portfolio invariance and covariance comparison}
\label{ssec:invariance}

The previous subsection shows that portfolio constraints can make the training loss insensitive to some entries of the covariance matrix. However, even without short-sale constraints, different covariance matrices can produce exactly the same minimum-variance portfolio.

For any fully invested portfolio ($\mathbf{1}^T \mathbf{w} = 1$), multiplying the covariance matrix by a positive constant $a > 0$ and adding a uniform shift $b \mathbf{1}\mathbf{1}^T$ gives
\begin{equation}
\mathbf{w}^T
\bigl(a \hat{\boldsymbol{\Sigma}} + b \mathbf{1}\mathbf{1}^T\bigr)
\mathbf{w}
= a\, \mathbf{w}^T \hat{\boldsymbol{\Sigma}} \mathbf{w} + b,
\label{eq:main_scale_inv}
\end{equation}
where $b$ is chosen such that the transformed covariance matrix remains positive definite. Neither transformation changes the optimal portfolio weights under any of the three portfolio rules. Since the training loss depends on the predicted covariance matrix only through these weights, it cannot distinguish between covariance matrices related by these transformations. Comparing raw covariance or correlation entries across models may therefore reveal differences that have no effect on portfolio decisions.

To remove these two sources of ambiguity, we consider zero-net-investment portfolios. For any spread vector $\mathbf{p} \in \mathbb{R}^n$ satisfying $\mathbf{1}^T \mathbf{p} = 0$, the uniform covariance shift does not contribute to its predicted variance. Consider, for example, a spread assigning a total weight of $+1/2$ equally across high-beta stocks ($\mathcal{H}$) and $-1/2$ equally across low-beta stocks ($\mathcal{L}$).
Its predicted variance is
\begin{equation}
\mathbf{p}^T \hat{\boldsymbol{\Sigma}} \mathbf{p}
= \frac{1}{4}
\bigl(\bar{\sigma}_{\mathcal{H}\mathcal{H}} + \bar{\sigma}_{\mathcal{L}\mathcal{L}}
- 2\bar{\sigma}_{\mathcal{H}\mathcal{L}}\bigr),
\label{eq:spread_var}
\end{equation}
where $\bar{\sigma}_{\mathcal{H}\mathcal{H}}$ and $\bar{\sigma}_{\mathcal{L}\mathcal{L}}$ are the average covariances (including variances) within the two groups, and $\bar{\sigma}_{\mathcal{H}\mathcal{L}}$ is the average covariance between them. A uniform shift adds the same constant to all three terms and therefore cancels out. Dividing each spread variance by the sum of the variances of several spreads also removes the overall scale $a$.

Eq.~\eqref{eq:spread_var} connects this comparison to the gradient sparsity discussed in Section~\ref{ssec:gradients}. When high-beta stocks are excluded from the long-only portfolio, covariance entries involving these stocks receive no direct training gradient. Comparing relative spread variances allows us to investigate whether this lack of direct supervision affects the learned covariance structure. 

The scale and shift invariance in Eq.~\eqref{eq:main_scale_inv} is a matrix analogue of the underidentification noted in decision-focused learning~\cite{lee2026cpr,chan2025}, where distinct forecasts yield the same decision and the same task loss. That ambiguity persists even when short sales are allowed. Because the budget-only rule in Eq.~\eqref{eq:closedform} depends only on the direction of $\hat{\boldsymbol{\Sigma}}^{-1}\mathbf{1}$, two positive-definite matrices can generate identical unconstrained weights while implying different long-only portfolios. Nested feasible sets alone therefore do not guarantee that an $\text{LS}$-trained covariance model transfers cleanly to $\text{LO}$, making cross-mandate transfer a genuine empirical question.

\section{Experimental design}
\label{sec:data}

To isolate the effect of portfolio constraints during training, we run a paired crossed experiment over 26 years of US equities (2000--2025). Every test year, we fit two matched networks on the same expanding history, one with the budget-only rule ($\text{LS}$) and one with the long-only rule ($\text{LO}$). A third model starts from the fitted $\text{LO}$ network and allows short exposure of up to 5\% of capital ($g = 1.1$). We then test every network under both the $\text{LS}$ and $\text{LO}$ rules on the exact same dates and stock universes. For a given set of portfolio constraints at evaluation, differences in performance arise from the covariance forecasts learned during training.

\subsection{Data and training protocol}
\label{ssec:sample}

We use daily total returns, prices and volumes for US stocks from Norgate Data, including delisted securities~\cite{norgateStocks}. At each rebalance, we select the 1,000 largest eligible stocks by market capitalization as of the previous trading session, using data from Sharadar~\cite{sharadarDaily}. We use SEC filings to identify foreign issuers and obtain industry classifications~\cite{secFilings}. The eligibility criteria are detailed in Appendix~\ref{app:selection}. We select trading dates at five-session intervals starting with the first session of each year. On each trading date, all models use the same history of $\Delta t_{\text{in}} = 1{,}200$ trading days through that day's close. We execute orders at the next close and hold the weights fixed for $\Delta t_{\text{out}} = 5$ trading days without transaction costs. Each portfolio uses the model for the year of its trading date, even when the holding period extends into January. This gives $m = 1{,}321$ complete holding periods from 2000 to 2025.

Networks are refitted each year on an expanding sample of trading dates starting in December 1998, with every five-day training target ending before the test year begins. Earlier Norgate observations, dating back to 1990, supply return histories. Each training example draws between 50 and 500 stocks over a trailing window of 600 to 1{,}200 days and minimizes the five-day realized variance of Eq.~\eqref{eq:loss} (Appendix~\ref{app:selection}). Within each year, the $\text{LS}$ and $\text{LO}$ models share the same initial weights and the same sequence of batches for 100 epochs. For the capped model, we start from the final $\text{LO}$ weights and fine-tune the network for ten epochs under the new constraint. All models are evaluated on 1{,}000-stock universes, larger than any seen during training.

During training, the LS layer differentiates directly through Eq.~\eqref{eq:closedform}. Both constrained layers (LO and $g=1.1$) use an active-set solver that verifies forward optimality and differentiates through the KKT conditions on the active stocks (Appendices~\ref{app:nondiff} and~\ref{ssec:implementation}).  At evaluation, all covariance forecasts are processed using the same closed-form LS solution and the same double-precision LO solver, ensuring that differences in realized risk within each evaluation setting arise from the covariance estimates.

\subsection{Evaluation methodology}
\label{ssec:measures}

Our empirical evaluation examines both the realized risk of the portfolios constructed from the covariance forecasts and the accuracy of the forecasts themselves. We first assess how the constraints imposed during training affect realized minimum-variance portfolio risk under different evaluation constraints. We then evaluate the accuracy of the estimated relative variances of  long-short portfolios. Finally, we investigate whether differences in covariance forecasts translate into differences in realized risk when portfolio decisions are constrained.

Let $\hat{\boldsymbol{\Sigma}}_{\mathrm{LS},t}$ and $\hat{\boldsymbol{\Sigma}}_{\mathrm{LO},t}$ denote the covariance forecasts obtained from the LS- and LO-trained networks at rebalancing date $t$, respectively. Following Eq.~\eqref{eq:loss}, $\ell_t(\mathrm{LS}\mid\hat{\boldsymbol{\Sigma}}_{\mathrm{LO},t})$ denotes the realized variance of the long-short portfolio constructed using the LO covariance forecast. The realized covariance matrix $\boldsymbol{\Sigma}_t^{\mathrm{out}}$ is computed over the five holding days using a normalization factor of $1/5$.

We measure realized portfolio risk by averaging the loss over the $m=1{,}321$ holding periods,
\begin{equation}
\bar{\ell}(\mathrm{LS}\mid\hat{\boldsymbol{\Sigma}}_{\mathrm{LO}})
=
\frac{1}{m}\sum_{t=1}^{m}
\ell_t(\mathrm{LS}\mid\hat{\boldsymbol{\Sigma}}_{\mathrm{LO},t}),
\label{eq:window_variance}
\end{equation}
where, in the aggregate notation, the time index of the covariance forecast is omitted. The other combinations of portfolio optimization problems and covariance estimators are evaluated analogously.

To quantify the effect of using different portfolio constraints during training and evaluation, we define the relative variance differences
\begin{equation}
\begin{aligned}
\delta_{\mathrm{LS}} :=
100\left(
\frac{
\bar{\ell}(\mathrm{LS}\mid\hat{\boldsymbol{\Sigma}}_{\mathrm{LO}})
}{
\bar{\ell}(\mathrm{LS}\mid\hat{\boldsymbol{\Sigma}}_{\mathrm{LS}})
}-1
\right), & &
\delta_{\mathrm{LO}} :=
100\left(
\frac{
\bar{\ell}(\mathrm{LO}\mid\hat{\boldsymbol{\Sigma}}_{\mathrm{LS}})
}{
\bar{\ell}(\mathrm{LO}\mid\hat{\boldsymbol{\Sigma}}_{\mathrm{LO}})
}-1
\right).
\end{aligned}
\label{eq:relative_variance}
\end{equation}
Both quantities are expressed in percent, with positive values indicating higher realized variance when training and evaluation constraints differ.

To assess whether the effect of training constraints depends on the portfolio optimization problem used at evaluation, we define the interaction ratio
\begin{equation}
\eta :=
\frac{
\bar{\ell}(\mathrm{LS}\mid\hat{\boldsymbol{\Sigma}}_{\mathrm{LO}})
\bar{\ell}(\mathrm{LO}\mid\hat{\boldsymbol{\Sigma}}_{\mathrm{LS}})
}{
\bar{\ell}(\mathrm{LS}\mid\hat{\boldsymbol{\Sigma}}_{\mathrm{LS}})
\bar{\ell}(\mathrm{LO}\mid\hat{\boldsymbol{\Sigma}}_{\mathrm{LO}})
}
=
\left(1+\frac{\delta_{\mathrm{LS}}}{100}\right)
\left(1+\frac{\delta_{\mathrm{LO}}}{100}\right).
\label{eq:interaction_ratio}
\end{equation}
The interaction ratio equals one if switching from LS to LO training changes realized variance by the same multiplicative factor under both portfolio optimization problems.

As benchmarks, we consider the Ledoit--Wolf linear shrinkage estimator~\cite{ledoit2004well}, evaluated under both budget-only and long-only constraints, and the equal-weight portfolio~\cite{demiguel2009naive}. Sampling uncertainty is quantified using a paired circular block bootstrap~\cite{politis1992circular}, applied within each test year using identical resampling indices across all models (Appendix~\ref{app:robustness}).

The portfolio-level comparisons above cannot establish whether the networks learn equally accurate covariance estimates. As discussed in Section~\ref{ssec:invariance}, different covariance
matrices can produce identical minimum-variance portfolios. We therefore complement the portfolio risk analysis by examining the accuracy of the predicted relative variances of long-short portfolios constructed from groups of stocks with different economic characteristics. For each characteristic, we construct a zero-net-investment portfolio (hereafter referred to as a spread) by assigning equal positive weights to stocks in one group and equal negative weights to stocks in the other, with total weights of $+1/2$ and $-1/2$, respectively. The predicted variance of each portfolio depends on both the covariances within the two groups and the cross-covariances between them. We consider five such spreads: high- minus low-beta, manufacturing minus utilities, financials minus nonfinancials, small- minus large-cap, and past winners minus past losers (Appendix~\ref{app:contrasts}). Putting the five spread vectors at window $t$ as the columns of $\mathbf{P}_t \in \mathbb{R}^{n \times 5}$, we normalize the predicted and realized spread covariance matrices by their trace,
\begin{equation}
\mathbf{M}_t(\mathbf{A}) := \frac{\mathbf{P}_t^T \mathbf{A} \mathbf{P}_t}{\mathrm{tr}\bigl(\mathbf{P}_t^T \mathbf{A} \mathbf{P}_t\bigr)}, \qquad \mathbf{A} \in \{\hat{\boldsymbol{\Sigma}}_t, \boldsymbol{\Sigma}_t^{\text{out}}\}.
\label{eq:spread_shares}
\end{equation}
Each diagonal entry $M_{t,kk}(\mathbf{A})$ represents the variance of spread $k$ relative to the sum of the variances of all five spreads. We compare the covariance estimates obtained under LO and LS training using the mean difference in variance shares,
\begin{equation}
\Delta_k^{\mathrm{share}} :=
\frac{100}{|\mathcal{T}|}\sum_{t\in\mathcal{T}}
\left[M_{t,kk}(\hat{\boldsymbol{\Sigma}}_{\mathrm{LO},t})-M_{t,kk}(\hat{\boldsymbol{\Sigma}}_{\mathrm{LS},t})\right],
\label{eq:share_difference}
\end{equation}
and the relative change in mean squared forecasting error,
\begin{equation}
\Delta_k^{\mathrm{MSE}} :=
100\left(
\frac{\sum_{t\in\mathcal{T}}\left[M_{t,kk}(\hat{\boldsymbol{\Sigma}}_{\mathrm{LO},t})-M_{t,kk}(\boldsymbol{\Sigma}_t^{\mathrm{out}})\right]^2}
{\sum_{t\in\mathcal{T}}\left[M_{t,kk}(\hat{\boldsymbol{\Sigma}}_{\mathrm{LS},t})-M_{t,kk}(\boldsymbol{\Sigma}_t^{\mathrm{out}})\right]^2}
-1
\right),
\label{eq:share_error}
\end{equation}
where $\mathcal{T}$ is the common set of valid holding periods. The former measures the difference in forecasting bias in percentage points, while the latter measures the percentage change in forecasting error. Positive values of $\Delta_k^{\mathrm{MSE}}$ indicate lower forecasting accuracy under LO training.

Differences in covariance forecasting accuracy do not necessarily translate into differences in realized portfolio risk, particularly when portfolio weights are subject to binding constraints. To illustrate this effect, we consider a constrained market-hedging problem. For each spread $k$, we construct a portfolio $\mathbf{m}_t + h_{t,k}\mathbf{p}_{t,k}$, where $\mathbf{m}_t$ is the market capitalization-weighted portfolio and $h_{t,k}$ is the exposure to the spread. We minimize the predicted portfolio variance subject to $h_{t,k} \in [-0.25, 0.25]$, which gives the  optimal hedge ratio
\begin{equation}
\hat{h}_{t,k} = \min\left\{0.25,\;
\max\left\{-0.25,\;
-\frac{\mathbf{m}_t^T \hat{\boldsymbol{\Sigma}}_t \mathbf{p}_{t,k}}
{\mathbf{p}_{t,k}^T \hat{\boldsymbol{\Sigma}}_t \mathbf{p}_{t,k}}
\right\}\right\}.
\label{eq:hedge_ratio}
\end{equation}
Let $\mathcal{P}_{t,k}$ denote the constrained hedging problem for spread $k$ at date $t$. We compare the realized variance of the hedged portfolios through
\begin{equation}
\Delta_k^{\mathrm{hedge}} := 100\left(\frac{\sum_{t\in\mathcal{T}_k}\ell_t(\mathcal{P}_{t,k}\mid\hat{\boldsymbol{\Sigma}}_{\mathrm{LO},t})}{\sum_{t\in\mathcal{T}_k}\ell_t(\mathcal{P}_{t,k}\mid\hat{\boldsymbol{\Sigma}}_{\mathrm{LS},t})}-1\right),
\label{eq:hedge_variance}
\end{equation}
where $\mathcal{T}_k$ is the set of valid holding periods for spread $k$. If both forecasts lead to the same binding bound on the hedge ratio, the resulting portfolios are identical despite potentially substantial differences in the underlying covariance estimates.

\section{Results}
\label{sec:results}

\subsection{The effect of training constraints on portfolio risk}
\label{ssec:risk}
The results in Table~\ref{tab:crossed-risk} reveal a clear asymmetry when the portfolio constraints used during training differ from those imposed at evaluation. Networks trained without short-sale constraints perform well on long-only portfolios, but the reverse is not true. Under long-only evaluation, the $\text{LS}$- and $\text{LO}$-trained networks achieve nearly identical annualized volatilities (10.54\% and 10.69\%, respectively). The relative difference in realized variance ($\delta_{\mathrm{LO}}$) favors $\text{LS}$ training by 2.78\%. The upper end of the 95\% bootstrap confidence interval lies just above zero.

\begin{table}[!htbp]
\centering
\begin{tabular}{lcc}
\toprule
 & LS evaluation & LO evaluation \\
\midrule
\multicolumn{3}{l}{Annualized risk (\%)} \\
\quad LS training & 8.31 & 10.54 \\
\quad LO training & 9.49 & 10.69 \\
\quad Gross cap $g=1.1$ fine-tuning & 8.90 & 10.72 \\
\quad Linear shrinkage & 9.79 & 11.61 \\
\quad Equal weight & 19.45 & 19.45 \\
\midrule
Mismatched relative to matched (\%) & $+30.58$ [18.36, 41.28] & $-2.78$ [$-5.56$, 0.02] \\
Gross-capped vs.\ LO training (\%) & $-12.10$ [$-16.25$, $-6.21$] & $+0.56$ [$-0.72$, 1.98] \\
\cmidrule(lr){2-3}
Interaction ratio & \multicolumn{2}{c}{1.269 [1.133, 1.395]} \\
\bottomrule
\end{tabular}
\caption{Realized portfolio risk and relative variance differences across training and evaluation settings over 1,321 five-day windows (2000--2025). Risk is reported as annualized volatility (\%), computed from the mean loss $\bar{\ell}$ in Eq.~\eqref{eq:window_variance}. The mismatched-to-matched variance differences and the interaction ratio are defined in Eqs.~\eqref{eq:relative_variance} and~\eqref{eq:interaction_ratio}, respectively. The gross-capped comparison reports the percentage change in variance
relative to LO training. Brackets indicate 95\% paired block-bootstrap confidence intervals conditional on the fitted models. The capped model is fine-tuned from the final LO weights.}
\label{tab:crossed-risk}
\end{table}

\begin{figure}[!htb]
\centering
\includegraphics[width=0.94\linewidth]{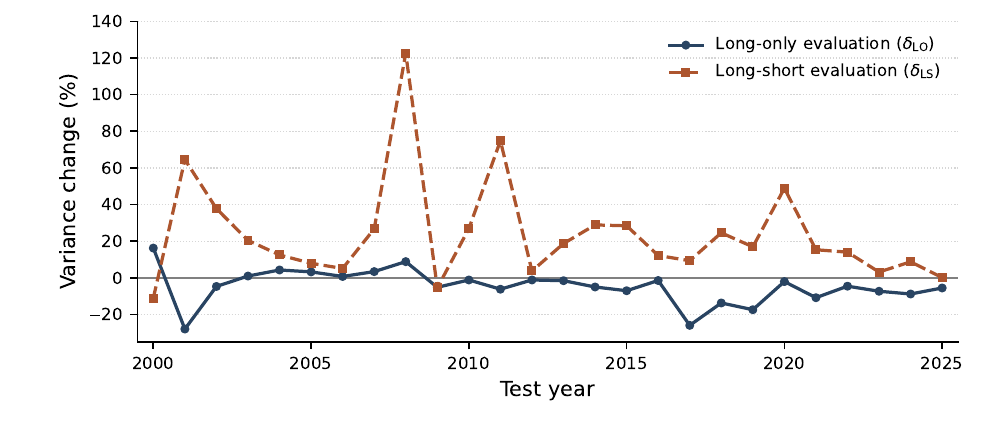}
\caption{Annual relative variance differences between LS and LO training, 2000--2025, grouped by the year of the trading date and computed using Eq.~\eqref{eq:relative_variance}. Solid blue circles compare LS with LO training under long-only evaluation, while dashed rust squares compare LO with LS training under long-short evaluation. Positive values indicate higher realized variance when training and evaluation constraints differ. Each model is fitted once per year. Full-sample estimates and confidence intervals are reported in Table~\ref{tab:crossed-risk}.}
\label{fig:annual}
\end{figure}

Under long-short evaluation, however, using the $\text{LO}$-trained network instead of the $\text{LS}$-trained network increases annualized volatility from 8.31\% to 9.49\%, corresponding to a 30.58\% increase in realized variance ($\delta_{\mathrm{LS}}$ in Eq.~\eqref{eq:relative_variance}). The interaction ratio ($\eta$) is 1.269, with a 95\% confidence interval of $[1.133, 1.395]$, confirming that the effect of training constraints differs significantly between the two evaluation settings.
To assess whether this asymmetry persists over time, Figure~\ref{fig:annual} reports the variance differences for each test year. Under long-short evaluation, $\text{LO}$ training leads to higher realized variance in 24 of the 26 test years, with particularly large differences in volatile years such as 2008, 2011, and 2020. Under long-only evaluation, $\text{LS}$ training yields lower realized variance in 19 of the 26 years, including every year from 2009 to 2025.

To investigate the role of gradient sparsity discussed in Section~\ref{ssec:gradients}, we relax the long-only constraint for ten additional epochs by imposing a gross-exposure cap of $g = 1.1$, which allows a total short exposure of at most 5\% of capital. Under long-short evaluation, fine-tuning reduces annualized volatility from 9.49\% to 8.90\%, corresponding to a 12.10\% reduction in realized variance relative to $\text{LO}$ training (Table~\ref{tab:crossed-risk}). This removes about half of the variance gap between $\text{LO}$ and $\text{LS}$ training (51.7\%, with a 95\% bootstrap confidence interval of $[37.8\%, 59.4\%]$). Under long-only evaluation, realized variance is $0.56\%$ higher than under $\text{LO}$ training, with a 95\% interval that includes zero.

These results are consistent with the gradient sparsity mechanism described in Section~\ref{ssec:gradients}. The comparison with Ledoit--Wolf linear shrinkage, which yields between 17\% and 21\% higher realized variance than the three neural estimators under long-only evaluation, also shows that covariance cleaning remains important even when short sales are forbidden. The robustness checks in Appendix~\ref{app:robustness} confirm the main findings under alternative risk
measures and across different subsamples.

This asymmetry is consistent with constraint overfitting on a large equity universe, matching recent observations that decision-focused models fitted to one set of constraints lose accuracy when those constraints change at test time~\cite{berden2024,tang2023,lee2026pear}. Proposed remedies rely on training across multiple constraint sets~\cite{tang2023}, conditioning the network on the constraints~\cite{berden2024}, or injecting normal-space gradients inside the constrained layer~\cite{lee2026pear}. In our nested minimum-variance mandates, long-only training offers no detectable risk reduction even on long-only portfolios, so training on the unconstrained formula preserves transferability without extra architecture or retraining.

\subsection{Effects of training constraints on covariance estimates}
\label{ssec:spread-results}

We now investigate how the constraints imposed during training affect the estimated covariance structure. We first qualitatively compare the correlation matrices at a single rebalancing date, and then extend the analysis to the full test period using the five spreads introduced in Section~\ref{ssec:measures}.

\begin{figure}[!htbp]
\centering
\includegraphics[width=\linewidth]{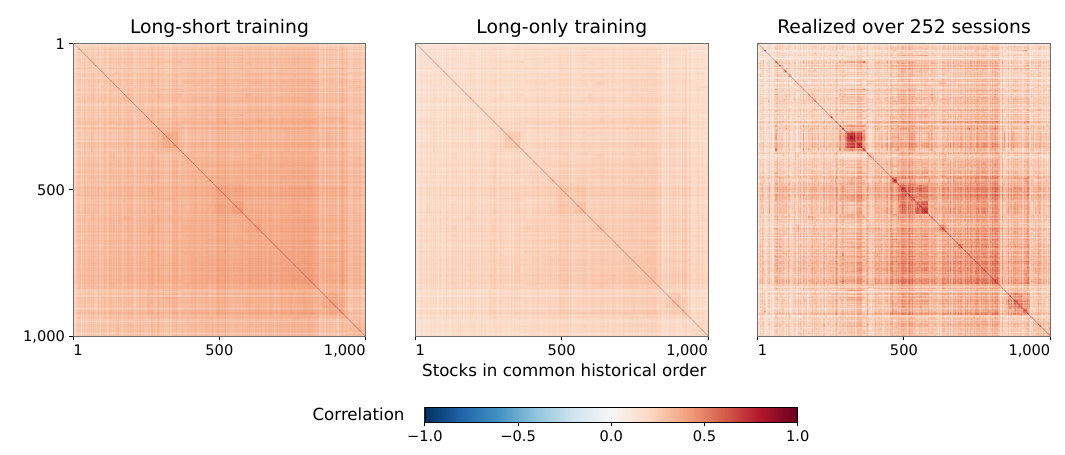}
\caption{Correlation matrices for the fixed universe of 1,000 stocks selected on 2 January 2013. The left and middle panels show the correlations implied by $\hat{\boldsymbol{\Sigma}}_{\mathrm{LS},t}$ and $\hat{\boldsymbol{\Sigma}}_{\mathrm{LO},t}$ from the LS- and LO-trained networks, respectively, while the right panel shows the realized correlation matrix over the subsequent 252 trading sessions (4 January 2013--3 January 2014), with missing returns (0.79\%) set to zero. Mean off-diagonal correlations are 0.320, 0.209, and 0.283, respectively, compared with a realized mean of 0.190 over the five-day holding period. Stocks are ordered identically across panels using average-linkage clustering with distances $\sqrt{2(1-\rho_{ij})}$ computed from the preceding 1,200 trading sessions~\cite{mantegna1999hierarchical,tumminello2010correlation}. All panels share a common color scale from $-1$ to $+1$.}
\label{fig:paired-correlations}
\end{figure}

Figure~\ref{fig:paired-correlations} shows the correlation matrices estimated on 2 January 2013 for 1,000 stocks, together with the correlation matrix realized over the following 252 trading days. Stocks are ordered using hierarchical clustering based on historical returns. Both estimates exhibit less dispersion across correlation coefficients than the realized matrix. However, the $\text{LS}$-trained network produces more pronounced clusters along the diagonal than the $\text{LO}$-trained network. The average off-diagonal correlations are 0.320 and 0.209,
respectively, compared with 0.283 over the following year.

This comparison is only illustrative, as the realized correlations depend on the observation horizon. Moreover, as discussed in Section~\ref{ssec:invariance}, a uniform shift in the covariance matrix can change its correlation structure without affecting the minimum-variance portfolio weights. To account for this invariance and assess whether the differences persist across the full test period, we compare the relative spread variances defined in Eq.~\eqref{eq:spread_shares}.

Table~\ref{tab:economic-contrasts} shows how long-only training affects the relative risk assigned to the five spreads. The variance share differences $\Delta_k^{\mathrm{share}}$ in Eq.~\eqref{eq:share_difference} indicate that, compared with LS training, LO training assigns a larger variance share to the beta, size, and momentum spreads, and a smaller share to the manufacturing--utilities and financials--nonfinancials spreads.

The relative MSE changes $\Delta_k^{\mathrm{MSE}}$ in Eq.~\eqref{eq:share_error} quantify the effect of these differences on forecasting accuracy. Both networks overestimate the variance share of the beta spread. Long-only training increases the average overestimate from 1.55 to 5.53 percentage points. The corresponding increase in mean squared error is 8.87\%, but its confidence interval includes zero. For manufacturing minus utilities, long-only training lowers the mean squared error by 6.06\%. For the remaining three spreads the intervals include zero.

\begin{table}[!htb]
\centering
\begingroup\small
\begin{tabular}{lccc}
\toprule
Spread & Share difference (pp) & MSE change (\%) & Hedge variance change (\%) \\
\midrule
High minus low beta & $+3.98$ & $+8.87$ [$-0.07$, 17.60] & $+0.01$ [0.00, 0.04] \\
Manufacturing minus utilities & $-3.54$ & $-6.06$ [$-10.88$, $-1.23$] & $+0.05$ [$-0.19$, 0.30] \\
Financials minus nonfinancials & $-1.48$ & $-1.74$ [$-6.75$, 3.17] & $-0.26$ [$-0.59$, 0.05] \\
Small minus large & $+0.47$ & $+0.63$ [$-2.51$, 3.84] & $-0.08$ [$-0.38$, 0.20] \\
Winners minus losers & $+0.57$ & $+1.35$ [$-2.14$, 4.83] & $-0.01$ [$-0.13$, 0.11] \\
\bottomrule
\end{tabular}\par\endgroup
\caption{Risk forecasts and market hedges for the five spreads (2000--2025). The variance share differences $\Delta_k^{\mathrm{share}}$ and relative MSE changes $\Delta_k^{\mathrm{MSE}}$ are defined in Eqs.~\eqref{eq:share_difference} and~\eqref{eq:share_error}, respectively, and computed over 626 windows with all five shares defined. The last column reports the percentage change in realized hedge variance from LS to LO training using Eq.~\eqref{eq:hedge_variance} over all available windows (1,267 for beta, 666 for manufacturing minus utilities, 1,218 for financials minus nonfinancials and 1,321 each for size and momentum). Negative values in the last two columns favor LO training. Brackets indicate pointwise 95\% paired block-bootstrap confidence intervals without adjustment for multiple comparisons. Results over twenty trading days are reported in Appendix~\ref{app:contrasts}.}
\label{tab:economic-contrasts}
\end{table}

The last column of Table~\ref{tab:economic-contrasts} shows that differences in forecasting accuracy do not necessarily translate into differences in realized portfolio risk. For the beta spread, both networks choose the lower bound of $-0.25$ in 1,265 of the 1,267 eligible windows. Only two decisions can therefore account for the difference in realized hedge variance. At the five-day horizon, the confidence interval for the change in hedge variance includes zero for every spread.

These results illustrate why the similar realized risk observed under long-only evaluation in Table~\ref{tab:crossed-risk} does not imply that the two networks learn equally accurate covariance estimates.

Our spread results also clarify an open point in portfolio decision-focused learning. Studying return forecasts for mean-variance portfolios, Lee et al.~\cite{lee2025icaif} show that task-based gradients push predicted returns apart for held and excluded stocks, and argue that these biases can help under a fixed mandate. In our experiment the larger bias in the beta spread forecast has little effect on the constrained hedge. The spread comparison alone cannot tell us how much of the higher variance of the unconstrained portfolio is due to errors in beta risk.

\section{Conclusion}
\label{sec:conclusion}

Differentiating through a constrained optimization layer is often seen as the right way to match end-to-end training to a constrained portfolio mandate. For large-scale minimum-variance covariance estimation, our theory and experiments point the other way. Across the training examples we examined, the median long-only portfolio holds 17.3\% of eligible stocks. Roughly 97\% of stock pairs therefore receive zero direct gradient on a typical example.

Over 26 years of 1{,}000-stock US equity portfolios, training through an exact long-only layer gives no risk reduction over closed-form budget-only training on long-only portfolios, yet increases long-short variance by about 31\% overall and loses in 24 of 26 years. Ten further epochs allowing up to 5\% short exposure remove half of this excess long-short variance with little change in long-only risk, consistent with zero-weight exclusion playing a central role. The beta spread illustrates how a binding constraint can conceal differences in risk forecasts. Despite assigning different shares of risk to this spread, the two networks choose the same hedge in all but two windows.

In practice, this favors the simpler design. In our tests, a single covariance network trained through the fast, closed-form budget-only formula serves both mandates. This avoids solving quadratic programs inside the training loop or fitting a separate network for clients who cannot sell short.

Future work could investigate whether the effects of portfolio constraints on covariance learning extend beyond minimum-variance optimization, particularly to mean-variance portfolios and strategies subject to turnover or factor-exposure constraints. Extending the analysis to different covariance estimation architectures, investment universes, and forecasting horizons would also help establish the generality of our findings. Testing non-spectral parameterizations, such as factor or Cholesky models~\cite{butler2021,kim2025}, alongside smoothed or interior-barrier constrained layers~\cite{mandi2020intopt,veviurko2024,lee2026pear} would clarify how much of the long-only blind spot is mitigated by spectral parameter sharing in Eq.~\eqref{eq:spectral_grad} versus how much can be recovered without dropping the constraint.

A more fundamental question concerns the identification of covariance matrices through portfolio-based objectives. Even without short-sale constraints, minimizing realized portfolio variance does not uniquely identify the covariance matrix. Combining portfolio-based losses with covariance estimation objectives could therefore improve the quality of the learned risk models and their applicability beyond the portfolio optimization problem used during training. Hybrid losses that blend task risk with statistical prediction error have shown promise in related decision-focused settings~\cite{donti2017task,lee2025icaif,loke2026}, although balancing the two terms requires care when shared parameters face conflicting gradients~\cite{lee2026cpr}, and formalizing identifiability in this setting connects naturally to inverse optimization~\cite{chan2025}.

\section*{Acknowledgments}
This work was performed using HPC resources from the ``Mésocentre'' computing center of CentraleSupélec and École Normale Supérieure Paris-Saclay supported by CNRS and Région Île-de-France (\url{http://mesocentre.centralesupelec.fr/}).

\bibliographystyle{unsrt}
\bibliography{references}

\clearpage
\appendix
\section{KKT characterization and implicit differentiation}
\label{app:implicit_diff}

This appendix derives the gradient in Equation~\eqref{eq:grad_shat_main}. All derivatives are taken with respect to the symmetric forecast $\hat{\boldsymbol{\Sigma}}$, with the realized covariance $\boldsymbol{\Sigma}^{\text{out}}$ held fixed.

\subsection{KKT characterization of the optimal portfolio}
\label{app:kkt}

For the long-only problem in Equation~\eqref{eq:layer}, write the Lagrangian as
\begin{equation}
\mathcal{J}(\mathbf{w},\lambda,\boldsymbol{\mu})
=\mathbf{w}^T\hat{\boldsymbol{\Sigma}}\mathbf{w}
 -\lambda(\mathbf{1}^T\mathbf{w}-1)-\boldsymbol{\mu}^T\mathbf{w},
\label{eq:app_lagrangian}
\end{equation}
where $\lambda\in\mathbb{R}$ is the budget multiplier and $\boldsymbol{\mu}\in\mathbb{R}^n$ collects the nonnegativity multipliers. The KKT conditions~\cite{kuhn1951nonlinear} are
\begin{equation}
\begin{aligned}
2\hat{\boldsymbol{\Sigma}}\mathbf{w}-\lambda\mathbf{1}-\boldsymbol{\mu}&=\mathbf{0},\\
\mathbf{1}^T\mathbf{w}&=1,\\
\mathbf{w}\geq\mathbf{0},\qquad\boldsymbol{\mu}&\geq\mathbf{0},\\
\mu_i w_i&=0,\qquad i=1,\ldots,n.
\end{aligned}
\label{eq:app_kkt}
\end{equation}
Taking the inner product of the stationarity condition with $\mathbf{w}$ and using the budget and complementarity conditions gives $\lambda=2\mathbf{w}^T\hat{\boldsymbol{\Sigma}}\mathbf{w}$. Hence $\mu_i=2[(\hat{\boldsymbol{\Sigma}}\mathbf{w})_i-\mathbf{w}^T\hat{\boldsymbol{\Sigma}}\mathbf{w}]$ measures how fast predicted variance rises when capital moves into stock $i$, as used in Section~\ref{ssec:gradients}.

\begin{assumption}[Positive definiteness]
\label{ass:pd}
The forecast satisfies $\hat{\boldsymbol{\Sigma}}\succ 0$.
\end{assumption}

\begin{proposition}[KKT characterization]
\label{prop:kkt}
Under Assumption~\ref{ass:pd}, Equation~\eqref{eq:layer} has a unique solution, and a feasible portfolio is optimal if and only if it admits multipliers satisfying Equation~\eqref{eq:app_kkt}.
\end{proposition}
\begin{proof}
The objective is strictly convex and the simplex is nonempty and compact, so the minimizer exists and is unique. The equal-weight vector $\mathbf{1}/n$ satisfies the inequality constraints strictly, so Slater's condition holds and the KKT conditions are necessary; convexity makes them sufficient.
\end{proof}

\subsection{Implicit differentiation of the optimality system}
\label{app:implicit}

\begin{assumption}[Strict complementarity]
\label{ass:strict}
At the optimum, $w_i^*=0$ implies $\mu_i^*>0$.
\end{assumption}
This assumption rules out a stock with both zero weight and zero multiplier. Together with positive definiteness, it keeps the set of held stocks $\mathcal{A}=\{i \mid w_i^*>0\}$ locally stable.

Consider a symmetric direction $\mathbf{H}\in\mathbb{S}^n$ and the perturbation $\hat{\boldsymbol{\Sigma}}(\varepsilon)=\hat{\boldsymbol{\Sigma}}+\varepsilon\mathbf{H}$, and let $d\mathbf{w}$, $d\boldsymbol{\mu}$ and $d\lambda$ denote the derivatives of the primal and dual solutions at $\varepsilon=0$. Differentiating stationarity, the budget constraint and complementary slackness gives
\begin{align}
2\hat{\boldsymbol{\Sigma}}\,d\mathbf{w}-d\boldsymbol{\mu}-d\lambda\,\mathbf{1}
 &=-2\mathbf{H}\mathbf{w}^*,\label{eq:app_diff_stationarity}\\
\mathbf{1}^T d\mathbf{w}&=0,\label{eq:app_diff_budget}\\
\operatorname{Diag}(\boldsymbol{\mu}^*)\,d\mathbf{w}
 +\operatorname{Diag}(\mathbf{w}^*)\,d\boldsymbol{\mu}&=\mathbf{0}.
\label{eq:app_diff_complementarity}
\end{align}
Stacking these equations in the order stationarity, complementarity and budget gives the linear system
\begin{equation}
\mathbf{K}
\begin{pmatrix}d\mathbf{w}\\ d\boldsymbol{\mu}\\ d\lambda\end{pmatrix}
=\begin{pmatrix}-2\mathbf{H}\mathbf{w}^*\\\mathbf{0}\\0\end{pmatrix},
\qquad
\mathbf{K}=
\begin{pmatrix}
2\hat{\boldsymbol{\Sigma}}&-\mathbf{I}_n&-\mathbf{1}\\
\operatorname{Diag}(\boldsymbol{\mu}^*)&\operatorname{Diag}(\mathbf{w}^*)&\mathbf{0}\\
\mathbf{1}^T&\mathbf{0}^T&0
\end{pmatrix},
\label{eq:app_jac}
\end{equation}
where $\mathbf{K}\in\mathbb{R}^{(2n+1)\times(2n+1)}$ and the perturbation enters only through the right-hand side.

\begin{lemma}[Invertibility]
\label{lem:inv}
Under Assumptions~\ref{ass:pd} and~\ref{ass:strict}, $\mathbf{K}$ is invertible.
\end{lemma}
\begin{proof}
Suppose $(\mathbf{u},\mathbf{v},\alpha)\in\mathbb{R}^n\times\mathbb{R}^n\times\mathbb{R}$ lies in the null space of $\mathbf{K}$. The second block row gives $\mu_i^* u_i+w_i^* v_i=0$ for every $i$. On $\mathcal{A}$, where $w_i^*>0$ and $\mu_i^*=0$, this forces $v_i=0$, and on $\mathcal{A}^c$, where $w_i^*=0$ and strict complementarity gives $\mu_i^*>0$, it forces $u_i=0$, so $\mathbf{u}^T\mathbf{v}=0$. The other block rows give $2\hat{\boldsymbol{\Sigma}}\mathbf{u}-\mathbf{v}-\alpha\mathbf{1}=\mathbf{0}$ and $\mathbf{1}^T\mathbf{u}=0$, and multiplying the first of these by $\mathbf{u}^T$ yields $2\mathbf{u}^T\hat{\boldsymbol{\Sigma}}\mathbf{u}=0$, hence $\mathbf{u}=\mathbf{0}$ by Assumption~\ref{ass:pd}. Then $\mathbf{v}=-\alpha\mathbf{1}$. A fully invested portfolio has at least one positive weight and $v_i=0$ on its support, so $\alpha=0$ and $\mathbf{v}=\mathbf{0}$, and the null space is trivial.
\end{proof}

\begin{proposition}[Local derivative]
\label{prop:jac}
Under Assumptions~\ref{ass:pd} and~\ref{ass:strict}, the solution map is differentiable in a neighborhood of $\hat{\boldsymbol{\Sigma}}$, and its derivative in direction $\mathbf{H}$ is the unique solution of Equation~\eqref{eq:app_jac}.
\end{proposition}
\begin{proof}
Apply the implicit function theorem to the stationarity, budget and complementarity equalities, using Lemma~\ref{lem:inv}. By continuity, the weights on $\mathcal{A}$ and the multipliers on $\mathcal{A}^c$ remain positive in a sufficiently small neighborhood, and complementarity then keeps the remaining weights and multipliers at zero. The local solution of the equalities therefore also satisfies the inequalities, and by Proposition~\ref{prop:kkt} it is the unique optimizer.
\end{proof}

\subsection{Backward pass through an adjoint solve}
\label{app:vjp}

Let $\mathbf{q}=2\boldsymbol{\Sigma}^{\text{out}}\mathbf{w}^*$ be the gradient of the loss in Equation~\eqref{eq:loss} with respect to the weights, and define $\mathbf{y}=(\mathbf{y}_1^T,\mathbf{y}_2^T,y_3)^T\in\mathbb{R}^{2n+1}$, with $\mathbf{y}_1,\mathbf{y}_2\in\mathbb{R}^n$ and $y_3\in\mathbb{R}$, as the solution of the adjoint system
\begin{equation}
\mathbf{K}^T\mathbf{y}
=\begin{pmatrix}\mathbf{q}\\\mathbf{0}\\0\end{pmatrix}.
\label{eq:app_adjoint}
\end{equation}
For the direction $\mathbf{H}$, Equation~\eqref{eq:app_jac} then gives
\begin{equation}
d\ell=\mathbf{q}^T d\mathbf{w}
=\mathbf{y}^T\begin{pmatrix}-2\mathbf{H}\mathbf{w}^*\\\mathbf{0}\\0\end{pmatrix}
=-2\,\mathbf{y}_1^T\mathbf{H}\mathbf{w}^*.
\label{eq:app_adj_derivation}
\end{equation}
Because $\mathbf{H}$ is symmetric, this equals the Frobenius inner product $\langle\mathbf{G},\mathbf{H}\rangle_F$ with
\begin{equation}
\mathbf{G}=\nabla_{\hat{\boldsymbol{\Sigma}}}\ell
=-\bigl(\mathbf{y}_1(\mathbf{w}^*)^T+\mathbf{w}^*\mathbf{y}_1^T\bigr).
\label{eq:app_gradient}
\end{equation}
This convention treats perturbations as full symmetric matrices. If the independent upper-triangular entries are used as coordinates instead, the derivative with respect to an off-diagonal entry is $2G_{ij}$. One adjoint solve is enough, and the full Jacobian of the portfolio is never formed.

\subsection{Structure and interpretation of the gradient}
\label{app:gradient_structure}

The second block row of the adjoint system reads
\begin{equation}
-\mathbf{y}_1+\operatorname{Diag}(\mathbf{w}^*)\,\mathbf{y}_2=\mathbf{0},
\label{eq:app_y1_support}
\end{equation}
so $\mathbf{y}_1$, like $\mathbf{w}^*$, is zero outside $\mathcal{A}$, and every entry of $\mathbf{G}$ outside $\mathcal{A}\times \mathcal{A}$ is zero. A change to any covariance entry that involves an excluded stock therefore has no first-order effect on the optimal weights, although it can still change the multipliers of the excluded stocks.

The rank of $\mathbf{G}$ is limited as well, separately from where it is non-zero. As a sum of two outer products, $\mathbf{G}$ has rank at most two, so to first order everything one training example says about the forecast is carried by the two vectors $\mathbf{y}_1$ and $\mathbf{w}^*$, and even a gradient that is non-zero for every pair of stocks cannot inform every covariance direction. Conversely, a gradient confined to the held block can still reach parameters that act on the whole matrix. For a spectral model $\hat{\boldsymbol{\Sigma}}=\mathbf{B}\boldsymbol{\Lambda}\mathbf{B}^T$ with $\mathbf{B}$ held fixed, differentiating with respect to the $k$-th diagonal entry of $\boldsymbol{\Lambda}$ gives
\begin{equation}
\frac{\partial\ell}{\partial\Lambda_{kk}}
=\mathbf{b}_k^T\mathbf{G}\,\mathbf{b}_k,
\label{eq:spectral_gradient}
\end{equation}
where $\mathbf{b}_k$ is column $k$ of $\mathbf{B}$. Since $\mathbf{G}$ is zero outside $\mathcal{A}\times \mathcal{A}$, only the entries of $\mathbf{b}_k$ on held stocks enter, as in Equation~\eqref{eq:spectral_grad} of Section~\ref{ssec:gradients}. This derivative can be non-zero for every $k$ even when $\mathbf{G}$ is confined to a small held block, and a learned normalization adds further chain-rule terms. How much the zero-gradient region matters in practice must therefore be judged both on the covariance entries and on the network parameters, across the sequence of training examples.

\subsection{Points of nondifferentiability}
\label{app:nondiff}

If $w_i^*=\mu_i^*=0$ for some $i$, arbitrarily small perturbations can change the set of held stocks, and the classical Jacobian need not exist. The derivative above is valid at regular points, where this set is locally stable. Uniqueness of the portfolio follows from positive definiteness alone and holds even where smoothness fails. At a degenerate point, the derivative returned by a numerical layer depends on its differentiation and regularization conventions and is not an exact classical derivative. Recent work on nonsmooth implicit differentiation and conservative Jacobians provides a formal framework for analyzing these numerical conventions across active-set transitions~\cite{bolte2021,bolte2024}.

\section{Sample construction and training}\label{app:selection}

Norgate supplies daily total returns, unadjusted closing prices and
trading volumes. We restrict the investment universe to actively
traded common shares of US-incorporated companies. Through 21 March 2025, we also check the latest annual filing made public in the preceding 548 days. We exclude foreign filers on Forms 20-F and 40-F and issuers with reported SIC codes 6722, 6726 or 6798. Missing industry codes do not rule out a stock.

Eligible stocks have a closing price between USD~10 and USD~2,000 and at least five million estimated shares outstanding. We divide the previous session's Sharadar market capitalization by its closing price to estimate shares and require daily volume of at least 0.0005 times this estimate on each of the last five sessions. We require observations on all of the last twenty sessions, on at least 95\% of every 252-session span in the last 1,199 sessions and at least once before that period. For five-day and then twenty-day volatility we exclude stocks whose log volatility falls more than 1.5 interquartile ranges below the first quartile of the remaining cross-section, as well as stocks with zero volatility. We keep the largest eligible share class per Sharadar issuer. In descending order of capitalization, we skip any stock whose trailing 1,199-session return correlation with an already selected stock is at least 0.95. No filter uses advance notice of delisting.

Each training example draws 50 to 500 stocks and a history of 600 to 1,200 sessions; the history and its complete five-return target end before the test year. Missing past total returns are set to zero, and training uses only sampled stocks whose five target returns are all observed. The training code multiplies the loss of Equation~\eqref{eq:loss} by $n$, which rescales the loss of each example without changing which covariance entries receive a gradient. LS and LO training runs for 100 epochs of 500 batches of 32 examples with random seed 1729. It uses Adam~\cite{kingma2015adam} with a constant learning rate of 0.0001 and a clipping norm of 1~\cite{pascanu2013difficulty}, and accumulates gradients over two batches before each update. Paired LS and LO fits share the training examples and the initial backbone, and the network at the end of epoch 100 is the one evaluated. For the capped model, we initialize the network with the final LO weights, reset Adam with the same settings, and train at $g=1.1$ for 2{,}500 updates using the first 5{,}000 batches of LO training in the same order.

At evaluation, every method uses the same 1,200-session history for the stocks selected on the trading date, including stocks with incomplete future returns, and missing past returns enter that history as zeros. Portfolios are executed at the next close and held at fixed weights for five sessions, so each daily portfolio return is the weighted sum of that day's total stock returns, with the same weights on all five days. A stock whose return is missing on a holding day stays in the portfolio and contributes zero on that day. We include all trading dates with five full sessions available after execution and deduct no transaction costs. Linear shrinkage uses the same 1,200 trailing total returns, with missing returns set to zero and each stock's returns centered, and shrinks the sample covariance toward a scaled identity with the analytic Ledoit--Wolf intensity~\cite{ledoit2004well}.

\subsection{Forecast reconstruction and solver implementation}\label{ssec:implementation}

Let $\mathbf{V}$ hold the eigenvectors of the sample correlation matrix of the transformed returns, and let $\boldsymbol{\Lambda}$ and $\mathbf{D}$ be the diagonal matrices of cleaned eigenvalues and of cleaned volatilities, both obtained by inverting outputs of the network branches. When clipping is inactive, the forecast is
\begin{equation}\label{eq:correlation_normalization}
\hat{\boldsymbol{\Sigma}}=\mathbf{D}\mathbf{S}\mathbf{V}\boldsymbol{\Lambda}\mathbf{V}^T\mathbf{S}\mathbf{D},\qquad \mathbf{S}=\operatorname{Diag}\{\operatorname{diag}(\mathbf{V}\boldsymbol{\Lambda}\mathbf{V}^T)\}^{-1/2},
\end{equation}
with correlation matrix $\mathbf{S}\mathbf{V}\boldsymbol{\Lambda}\mathbf{V}^T\mathbf{S}$. With positive volatilities, a small positive floor on the cleaned eigenvalues $\boldsymbol{\Lambda}_\theta$ makes $\hat{\boldsymbol{\Sigma}}_\theta$ strictly positive definite, so the forward pass always has a unique optimal portfolio $\mathbf{w}^*(\hat{\boldsymbol{\Sigma}}_\theta)$.  Long-only training adds a diagonal regularization term of
$10^{-8}$ to $\hat{\boldsymbol{\Sigma}}$ and solves Eq.~\eqref{eq:layer} using an active-set method implemented in TensorFlow, which checks the relative optimality gap in double precision before returning single-precision weights to the loss. Across the LO training runs, the largest recorded gap was $9.98\times 10^{-7}$ before rounding and $7.58\times 10^{-3}$ after rounding. The backward pass computes the covariance gradient in Eq.~\eqref{eq:grad_shat_main} at a fixed active set. Under strict complementarity, this corresponds to the exact loss gradient, whereas at degenerate points the computed gradient depends on the differentiation convention (Appendix~\ref{app:nondiff}). At evaluation, we use the closed-form LS solution and a shared double-precision
LO solver for all covariance forecasts. The largest relative gap at evaluation was below $5\times 10^{-7}$.

Numerical validation of the constrained optimization layers includes optimality-gap checks and finite-difference comparisons away from changes in portfolio support and binding constraints. For the long-only formulation, we compare the implemented gradient with the derivative obtained by solving the optimality conditions at fixed support on the examples below. The maximum relative error in the covariance gradient is $3.68 \times 10^{-7}$.

To quantify the sparsity of the covariance gradient, we evaluate the final LO-trained networks on 4,160 training examples, taking four examples from each of 40 batches per year. The median proportion of eligible stocks receiving strictly positive weights is 17.3\%, with an interquartile range of 11.8--27.2\%. The corresponding median proportion of off-diagonal covariance entries within the active block is 2.9\%, with an interquartile range of 1.3--7.2\%. Covariance entries outside this block receive zero direct
gradient, while entries within the block may receive non-zero gradients.

\section{Robustness of the main comparison}\label{app:robustness}

Intervals for the annual experiments come from a circular block bootstrap with 5,000 replications and seed 1729. Within each test year, blocks of 13 consecutive windows are drawn circularly and concatenated, and the resampled years are then pooled. Every method uses the same draws, so each window stays paired across models and rules, and subset masks are applied after resampling.

Table~\ref{tab:robustness} repeats the comparison of Table~\ref{tab:crossed-risk} on the 828 windows in which all five returns are observed for every stock. The long-short difference and the interaction ratio change little. For the full sample, the upper endpoint of the long-only interval is close to zero. Table~\ref{tab:pooled-daily} reports annualized standard deviations over 6,534 distinct holding dates. The annual trading schedule leads to overlapping positions on 71 dates. On those dates we average the returns of the two active portfolios so that each date enters once.

\begin{table}[!htb]
\centering
\begingroup\small
\begin{tabular}{lccc}
\toprule
Windows & LS relative to LO, & LO relative to LS, & Interaction ratio \\
 & LO evaluation (\%) & LS evaluation (\%) & \\
\midrule
All windows (1,321) & $-2.78$ [$-5.56$, 0.02] & $+30.58$ [18.36, 41.28] & 1.269 [1.133, 1.395] \\
All returns observed (828) & $-3.37$ [$-6.26$, $-0.14$] & $+31.64$ [18.65, 41.64] & 1.272 [1.130, 1.387] \\
\bottomrule
\end{tabular}\par\endgroup
\caption{The comparison of Table~\ref{tab:crossed-risk} on all windows and on those with complete stock returns, 2000--2025. Variance differences are in percent of the variance of the training rule that matches the evaluation rule, so positive values mean higher variance for the mismatched rule. The columns report $\delta_{\mathrm{LO}}$ and $\delta_{\mathrm{LS}}$ from Equation~\eqref{eq:relative_variance} and the interaction ratio $\eta$ from Equation~\eqref{eq:interaction_ratio}. Brackets give 95\% paired block-bootstrap intervals given one training seed.}
\label{tab:robustness}
\end{table}

\begin{table}[!htb]
\centering
\begin{tabular}{lcc}
\toprule
Estimator & LS evaluation & LO evaluation \\
\midrule
LS training & 9.33 & 11.57 \\
LO training & 10.55 & 11.75 \\
Gross cap $g=1.1$ fine-tuning & 9.97 & 11.76 \\
Linear shrinkage & 11.04 & 12.81 \\
\bottomrule
\end{tabular}
\caption{Annualized volatility of pooled daily portfolio returns over the 6,534 distinct holding dates, 2000--2025, in percent. Weights are held fixed within each window and no costs are deducted. The equal-weight portfolio gives 21.35\%.}
\label{tab:pooled-daily}
\end{table}

\section{Construction of the five spreads}\label{app:contrasts}

The five spreads are zero-net long-short portfolios formed on each trading date. The beta, size and momentum spreads rank the $n$ eligible stocks with a valid characteristic at formation and set the upper third against the lower third, with $\lfloor n/3\rfloor$ stocks per leg and rank ties broken by the permanent security identifier, giving high minus low beta~\cite{fama1973risk}, small minus large capitalization~\cite{fama1993common}, and winners minus losers~\cite{jegadeesh1993returns}. Beta is the slope of a regression of daily stock returns on the market return weighted by lagged capitalization, estimated over up to 252 past sessions with at least 200 valid observations. For this regression we use days with an observed stock return and a complete set of returns for the market portfolio. Size is the previous session's market capitalization. Momentum is the return over the first 231 of the trailing 252 sessions, all of which must be observed, so the most recent 21 sessions are skipped~\cite{carhart1997persistence}. The industry spreads hold manufacturing against utilities and financial against nonfinancial stocks. We use the SIC code in the latest SEC filing public by the close of the trading date. We omit stocks with missing codes or ambiguous links from the industry spreads. The first two SIC digits are 20--39 for manufacturing, 49 for utilities and 60--67 for financials. A code is available for 26.9\% of stock-date observations. If the long leg $\mathcal{L}_+$ holds $n_+$ stocks and the short leg $\mathcal{L}_-$ holds $n_-$ stocks, spread $k$ has weights
\begin{equation}\label{eq:spread_weights_si}
\mathbf{p}_{t,k}=\frac{1}{2n_+}\,\mathbf{1}_{\mathcal{L}_+}-\frac{1}{2n_-}\,\mathbf{1}_{\mathcal{L}_-},
\end{equation}
where $\mathbf{1}_{\mathcal{L}}$ is the indicator vector of the set $\mathcal{L}$. A spread is used in a window when each leg holds at least 20 stocks.

The five vectors are the columns of $\mathbf{P}_t$, and the spread shares are the diagonal entries of $\mathbf{M}_t(\mathbf{A})$ in Equation~\eqref{eq:spread_shares} for $\mathbf{A}\in\{\hat{\boldsymbol{\Sigma}}_t,\boldsymbol{\Sigma}_t^{\text{out}}\}$. Because $\mathbf{P}_t^T\mathbf{1}=\mathbf{0}$, every $a>0$ and $b\ge0$ give
\begin{equation}\label{eq:spread_invariance_si}
\mathbf{M}_t\bigl(a\hat{\boldsymbol{\Sigma}}_t+b\mathbf{1}\mathbf{1}^T\bigr)=\mathbf{M}_t\bigl(\hat{\boldsymbol{\Sigma}}_t\bigr),
\end{equation}
so the forecast scale $a$ and a common shock $b$ with equal loadings on all stocks drop out. The shares describe five correlated spreads; they do not split stock risk into orthogonal or exhaustive factors. For the beta spread, whose legs are the high- and low-beta thirds, Equation~\eqref{eq:spread_var} of Section~\ref{ssec:invariance} shows which covariance blocks the spread variance depends on.

We can form all five spreads in 626 of the 1,321 windows. We use these windows for Eqs.~\eqref{eq:share_difference} and~\eqref{eq:share_error}. For the beta spread, the mean difference between predicted and realized variance shares is $+1.55$ percentage points under LS training and $+5.53$ percentage points under LO training.

The hedge adds $h_{t,k}\in[-0.25,0.25]$ units of a spread to the capitalization-weighted market portfolio, chooses $h_{t,k}$ to minimize predicted variance as in Equation~\eqref{eq:hedge_ratio}, and records the realized variance of the hedged position over the five holding days. Each hedge uses every window in which its own spread is defined. Both forecasts give $\hat{h}_{t,k}=-0.25$ in 1,265 of the 1,267 beta windows. Table~\ref{tab:economic-contrasts} reports all five spreads with pointwise intervals from the paired block bootstrap of Appendix~\ref{app:robustness}, without adjustment for multiple comparisons.

For the twenty-day comparison, we hold the spread weights and hedge ratios fixed for twenty trading days after execution. Of the 1,321 trading dates, 1,318 have a full twenty-day horizon.

\begin{table}[!htb]
\centering
\begingroup\small
\begin{tabular}{@{}lccc@{}}
\toprule
Spread & Share difference (pp) & MSE change (\%) & Hedge variance change (\%) \\
\midrule
High minus low beta & $+3.98$ & $+24.78$ [8.89, 43.03] & $+0.017$ [0.000, 0.048] \\
Manufacturing minus utilities & $-3.54$ & $-14.02$ [$-23.18$, $-3.97$] & $+0.194$ [0.057, 0.323] \\
Financials minus nonfinancials & $-1.48$ & $+5.61$ [$-4.29$, 15.76] & $-0.212$ [$-0.599$, 0.149] \\
Small minus large & $+0.47$ & $+2.86$ [$-3.50$, 10.82] & $-0.125$ [$-0.285$, 0.034] \\
Winners minus losers & $+0.57$ & $+2.71$ [$-3.24$, 8.22] & $-0.075$ [$-0.184$, 0.028] \\
\bottomrule
\end{tabular}\par\endgroup
\caption{Risk forecasts and market hedges for the five spreads over twenty trading days (2000--2025), using the same statistics as Table~\ref{tab:economic-contrasts}. The share comparisons use the same 626 windows at both horizons. The hedges use 1,264 windows for beta, 666 for manufacturing minus utilities, 1,218 for financials minus nonfinancials and 1,318 each for size and momentum. Brackets indicate pointwise 95\% paired block-bootstrap confidence intervals.}
\label{tab:economic-contrasts-20}
\end{table}

\end{document}